\documentclass[sigconf,nonacm]{acmart}

\setcopyright{none}
\AtBeginDocument{%
  }

\usepackage{multirow}
\usepackage{adjustbox}
\usepackage{enumitem}
\usepackage{subcaption}
\usepackage[table,dvipsnames]{xcolor}
\usepackage{pgf}
\usepackage{tikz}
\usepackage{pgfplots}
\usetikzlibrary{patterns}
\usepackage{subcaption}
\pgfplotsset{compat=1.18}

\setcopyright{acmlicensed}
\copyrightyear{2026}
\acmYear{2026}
\acmDOI{XXXXXXX.XXXXXXX}
\acmConference[Conference '26]{Proceedings of the 32nd ACM SIGKDD Conference on Knowledge Discovery and Data Mining}{August 2026}{TBD}
\acmISBN{978-1-4503-XXXX-X/2026/08}

\newcounter{obs}
\newcommand{\obsbox}[1]{\medskip\noindent\refstepcounter{obs}%
  \fcolorbox{black!60}{gray!8}{\parbox{0.955\columnwidth}{\textbf{Observation \theobs.} #1}}\medskip}
\newcommand{\dsname}{\textsc{AccessRec}}

\begin{document}

\title[\dsname{}: Benchmarking Recommendation for Users with Accessibility Needs]{Do Recommender Systems Serve Users with Accessibility Needs? Introducing the \dsname{} Benchmark}

\author{Van Quoc Chuong Nguyen}
\email{uqvngu29@uq.edu.au}
\orcid{0009-0007-2668-5780}
\affiliation{%
  \institution{The University of Queensland}
  \city{Brisbane}
  \country{Australia}}

\author{Tong Chen}
\email{tong.chen@uq.edu.au}
\affiliation{%
  \institution{The University of Queensland}
  \city{Brisbane}
  \country{Australia}}

\author{Hung Vinh Tran}
\email{h.v.tran@uq.edu.au}
\orcid{0009-0000-7615-3167}
\affiliation{%
  \institution{The University of Queensland}
  \city{Brisbane}
  \country{Australia}}

\author{Shazia Sadiq}
\email{shazia@eecs.uq.edu.au}
\orcid{0000-0001-6739-4145}
\affiliation{%
  \institution{The University of Queensland}
  \city{Brisbane}
  \country{Australia}}

\author{Jie Wang}
\email{j.wang16@uq.edu.au}
\affiliation{%
  \institution{The University of Queensland}
  \city{Brisbane}
  \country{Australia}}


\renewcommand{\shortauthors}{Nguyen et al.}

\begin{abstract}
Recommender systems (RSs) are the algorithmic backbone for personalization in various applications, and location-based services are no exception. Although a core task in such services is recommending points of interest (POIs) like hotels and restaurants that will be physically attended, discussions are scarce regarding the recommendation quality comparison between two user groups, namely users who have accessibility needs and general users who do not. Users with accessibility needs commonly have specialized, nuanced demands when visiting a venue, yet their minority status severely challenges data-driven RSs in capturing such needs. Current fairness studies in RSs typically define user groups by demographic attributes or statistics (e.g., age, gender, or interaction frequency) that are readily available, leaving a data gap for accessibility needs because this information is never recorded in existing recommendation datasets. 
To fill this gap and facilitate accessibility-oriented fairness research in RSs, we curate \dsname{} from two platforms, Yelp and TripAdvisor, spanning three geographical regions and comprising 130,161 users. Through the analysis of nearly one million user reviews, three human annotators jointly identify 5,522 users who self-disclose accessibility needs based on textual evidence.
Employing \dsname{}, we evaluate 17 recommenders from collaborative filtering, sequential, and generative paradigms. Despite having more interactions on average, user group with accessibility needs consistently receives lower recommendation accuracy than the general group.
We investigate this disparity through both interaction patterns and learned representations, evaluate the efficacy of five plug-in debiasing methods, and find a lack of consistent solutions for balancing intra-group utility and inter-group parity across all recommenders and datasets. As our initial benchmarking results highlight the urgency of accessibility-aware RSs, \dsname{} provides a data asset that officially puts users with accessibility needs under the spotlight and lays a foundation for subsequent research. \dsname{} is available at \url{https://anonymous.4open.science/r/AccessRec/}.
\end{abstract}




\maketitle

\vspace{-0.3cm}
\section{Introduction}
\label{sec:intro}

Recommender systems (RSs) support personalization across a wide range of applications by helping users discover items and services that match their preferences. In location-based services, a core task is point-of-interest (POI) recommendation~\cite{sun2020go, lian2020geography}, through which users discover venues like hotels, restaurants, and tourist attractions to visit. However, the physical layer of such services means that, for users with accessibility needs (e.g., caused by disability, age, temporary injury), venue choices depend on not only generic interests but also specialized, nuanced requirements that may concern themselves or someone accompanying them. As per accommodation research~\cite{darcy2010inherent}, distinct features and levels of accessibility support vary across individuals. 
Yet, the minority status of users with accessibility needs heavily hinders data-driven RSs when capturing those requirements. Consequently, this raises a fairness concern about whether users with accessibility needs receive recommendations of comparable quality to those provided to general users.

This concern links closely to group fairness in recommendation, which seeks equitable outcomes between advantaged and disadvantaged groups~\cite{wang2023survey}. Essentially, such comparisons necessitate identifying each user's group in the first place. Previous RS fairness studies have segmented users into groups using statistics derived from interaction histories like activity levels~\cite{yao2017beyond,li2021user}, or readily available demographic attributes like gender~\cite{kheya2025unmasking}. The availability of these attributes makes it possible to evaluate fairness across various user groups~\cite{zeng2024fairwithout}. For users with accessibility needs, however, group-based fairness evaluation is restricted by the absence of identifying labels in existing RS benchmarks. Such a data availability gap limits our ability both to assess how fairly recommenders serve this marginalized population and to develop dedicated methods that account for their needs.

We address this gap by introducing \textbf{\dsname{}}, a benchmark consisting of three datasets, to facilitate research in fairness-aware RSs focusing on users with accessibility needs. \dsname{} is motivated by review-based RSs, where textual user reviews can be leveraged to unveil fine-grained information about user preferences and demands~\cite{zhang2014explicit}. Furthermore, in location-based service platforms where users usually comment on their experiences of previous visits, a considerable number of reviews disclose a user's own accessibility needs, as well as provide substantive descriptions of accessibility features. As such, by examining review content as a reliable means to surface users with accessibility needs, we are presented with a viable opportunity to accumulate annotated data sources.
Despite this promise, a key challenge lies in accurately interpreting review texts to identify clues of accessibility needs, since users vary dramatically in review quality, types of accessibility impairments, and explicitness of their disclosures of accessibility needs. For a sizable RS dataset with tens of thousands of users/items and nearly a million reviews (see Table \ref{tab:stats}), human annotation alone inevitably struggles to scale efficiently and economically. 

Thus, constructing quality user group labels in \dsname{} further calls for contextual judgments at scale. Though a natural remedy is large language models (LLMs) as they have been widely used for generating annotations~\cite{ding2023gpt, tan2024large,zheng2023judging}, their annotations are never error-free, and a fully automated annotation pipeline can hardly produce reliable results without costly engineering efforts and human verification. To this end, we seek a middle ground by using LLM outputs to support candidate screening, while retaining human annotation for high-confidence candidates. 
Specifically, from all users, we form a smaller candidate pool by retaining users who are likely to have accessibility needs. This is achieved by leveraging a combination of keyword matching and LLM screening, where the LLM is calibrated in a high-recall setting to avoid missing the scarce true positives. After obtaining the candidate pool, three annotators are recruited at industry rates to inspect each candidate user's complete review history and provide accessibility state labels based on a consistent annotation guideline, amounting to approximately 1000 hours of manual annotation in total. A user is classified as having accessibility needs when the majority of annotators agree, with supporting textual evidence manually marked from relevant review spans.

\begin{figure*}[t]
    \centering
    \includegraphics[width=0.9\textwidth]{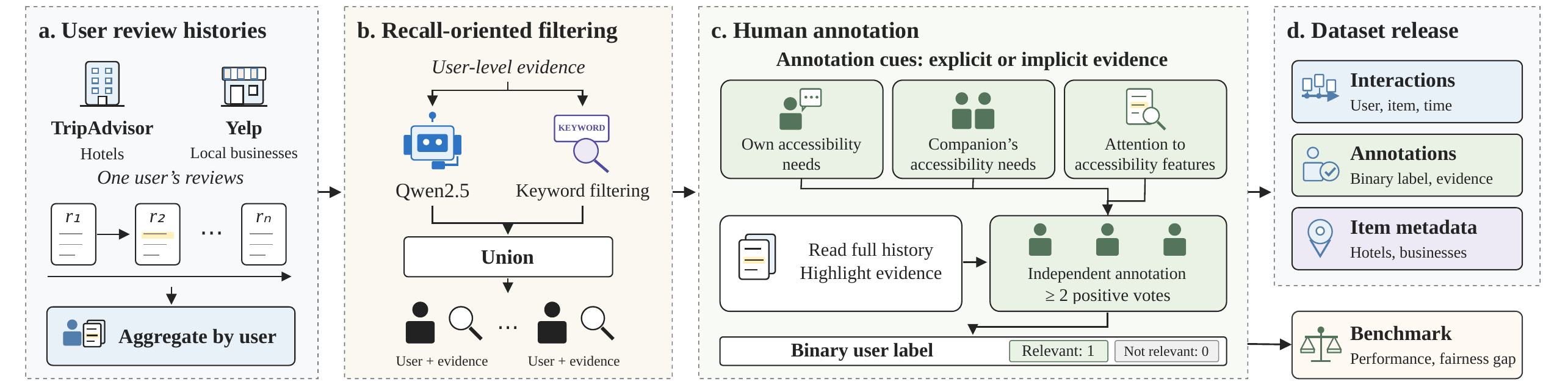}
    \vspace{-0.3cm}
    \caption{Overview of \dsname{} construction and evaluation. \textmd{
    Candidate users are identified through the union of LLM screening
    and keyword matching, followed by human annotation.
    The resulting labels support the evaluation of recommendation
    models and debiasing methods for users with accessibility needs
    and general users.}}
    \vspace{-0.3cm}
    \label{fig:accessibility_pipeline_wide}
\end{figure*}

Figure~\ref{fig:accessibility_pipeline_wide} summarizes the dataset construction and benchmark workflow. To ensure generalizability and diversity, we build \dsname{} with two English-based sources: our independently crawled hotel reviews from TripAdvisor\footnote{\url{https://www.tripadvisor.com/}} in Australia between January 2013 and February 2026, and the Yelp Open Dataset~\cite{yelpdata}, specifically two highly populated subsets from the states of Pennsylvania and Florida. Together, these three regional datasets comprise 130,161 anonymized users, 47,478 items, and over 1.7 million interactions with reviews. Notably, our pipeline screening (Section~\ref{sec:candidate-filtering}) effectively reduces the number of users passed on to human annotators to 45,918, where a total of  5,522 users with accessibility needs are identified under the consensus annotation rule. We release all collected interaction data and item metadata, with user labels and relevant review evidence for all three datasets. These aligned records allow recommendation models to be evaluated for users with accessibility needs under a common protocol. By preserving the evidence behind the labels, \dsname{} also provides a foundation for broader research on this population, including fairness-aware recommendation and explanations grounded in users' expressed experiences.

\dsname{} enables direct comparison of recommendation utility between two user groups, namely users with accessibility needs and the remaining ones, referred to as general users. Hence, we move beyond describing the data collection, and further conduct a series of benchmarking experiments to put quantitative recommendation fairness ~\cite{li2021leave} evaluation in the accessibility context for the first time. 
Firstly, comparing models across multiple datasets can reveal how different approaches and settings affect recommendation quality across user groups, and this becomes especially interesting given the multifaceted paradigms of existing RSs. For example, while recommenders based on classic collaborative filtering, sequential models, and generative models are all data-driven, their varying mechanisms for capturing user preferences are likely to cause different behaviors in accessibility-oriented fairness. This raises the first research question: \textbf{RQ1. For different recommendation backbones, how does recommendation utility differ between users with accessibility needs and general users across models and datasets?}

Measuring recommendation quality establishes the utility received by each group, but offers limited insight into how users' behavior is reflected in learned models. 
Thus, with the results obtained from RQ1, we further examine the observed interaction patterns of each group alongside learned latent representations, which allows us to investigate their relationships with group utility across recommendation paradigms. We thus address the question: \textbf{RQ2. How do interaction patterns and learned representations relate to any observed utility gaps across recommendation paradigms?} Finally, \dsname{} also enables the evaluation of existing debiasing methods dedicated to fair recommendation for users with accessibility needs. Such methods either intervene during model learning~\cite{yao2017beyond, wen2022distributionally,han2023processing} or re-rank recommendation lists after training~\cite{li2021user,naghiaei2022cpfair}, whose efficacy is only tested with simplified user group segmentation based on generic attributes. As a result, their intended benefits are yet to be examined against the accessibility-oriented group definition. 
So our third benchmarking question is: \textbf{RQ3. Can existing debiasing methods improve utility for users with accessibility needs and narrow the gap while limiting utility loss for general users?}

To answer these questions, we benchmark 17 recommendation models spanning three paradigms: general collaborative filtering, sequential recommendation, and generative recommendation. These include established baselines and recent approaches, allowing the benchmark to cover different modeling choices within each paradigm. 
All models are compared under the common leave-one-out evaluation protocol with full-item ranking~\cite{recbole} across the three regional datasets. 
We further evaluate five existing debiasing methods across six representative backbones, with two backbones from each paradigm. Our evaluation shows that users with accessibility needs receive lower recommendation accuracy across all benchmarked models and datasets, despite having longer interaction histories on average. Sequential and generative models generally provide higher utility to these users than general collaborative filtering models. Further analyses associate the utility gaps with the selection of less popular venues on Yelp and a lower prevalence of transitions shared with other users. The debiasing methods offer no consistent solution across all settings. For example, In-UCDS~\cite{han2023processing} is the most effective for general and sequential backbones, while Reg is the most effective for generative backbones. On Yelp, UFR~\cite{li2021user} often narrows the gap by reducing general users' accuracy, illustrating why group utility and parity need to be assessed jointly. In summary, our contributions are threefold:

\begin{enumerate}[noitemsep,topsep=0pt,leftmargin=*]
    \item \textbf{Annotated Datasets.}
    We introduce \dsname{}, comprising three regional recommendation datasets from two platforms, with human-annotated user group labels and supporting review evidence for supporting research on accessibility-oriented recommendation fairness.

    \item \textbf{Benchmarking.}
    We evaluate 17 recommendation models from three paradigms and five existing debiasing methods across six representative backbones, comparing group utility and performance disparities under a common evaluation protocol.

    \item \textbf{Analysis.}
    We examine the relationships between group utility, interaction patterns, and learned representations, and assess whether existing debiasing methods improve utility for users with accessibility needs while narrowing disparities and limiting utility loss for general users.
\end{enumerate}

\vspace{-0.3cm}
\section{Related Work}
\label{sec:related}
\subsection{Fairness in Recommendation}
Fairness in recommendation concerns whether recommender systems treat users and items equitably, and is studied from both the user side and the item side~\cite{wang2023survey, deldjoo2024fairness, zhao2025fairness}. Group fairness requires that different user groups receive comparable recommendation quality and is usually measured by the performance gap between them \cite{wei2022comprehensive, zeng2024fairwithout}. These groups are commonly defined by profile attributes, such as gender, age, or occupation \cite{wang2023survey, chen2025investigating}, and fairness-testing methods search for disadvantaged groups only among combinations of available attributes \cite{guo2023fairrec, wu2025no}. To reduce these gaps, pre-processing methods add synthetic users \cite{rastegarpanah2019fighting} or augment data with large language models \cite{li2025can}. In-processing methods re-weight training samples with inverse propensity weights (IPW)~\cite{liang2016causal}, penalize the difference between the groups' errors (Reg)~\cite{yao2017beyond}, minimize the loss of the worst-performing group as in S-DRO~\cite{sagawa2019distributionally, wen2022distributionally}, or learn fair user representations~\cite{wu2021learning, li2021towards, zhu2024adaptive}. Debiasing algorithms have also been developed for sequential recommenders \cite{li2022fairsr, zeng2024fairwithout, li2025reembedding}, and recent studies~\cite{zhang2023chatgpt, hua2024up5} examine user-side fairness based on large language models. \citet{yang2026pitfall} address popularity bias through regularization for semantic-ID-based recommenders.

User groups can also be defined by activity, as in user-oriented fairness~\cite{li2021user}, which treats the 5\% most active users as advantaged and the remaining users as disadvantaged. UFR~\cite{li2021user} and CPFair~\cite{naghiaei2022cpfair} re-rank the recommendation lists of a trained model to reduce the gap between these groups, and \citet{rahmani2022experiments} shows that the effect of such re-ranking depends strongly on how the groups are defined. Building on the view that inactive users receive poorer recommendations because their interactions are sparse, In-UCDS \cite{han2023processing}, II-GOOT \cite{han2024intra}, and HyperUOF \cite{han2024hypergraph} learn from similar active users during training. Recent research generally evaluates these activity-based methods on general collaborative-filtering models, with a focus on disparities between more and less active users. However, users with accessibility needs in \dsname{} exhibit different patterns, forming a small minority with longer interaction histories than general users, yet receiving lower accuracy under most models (Sections~\ref{sec:dataset} and~\ref{sec:results}). These results call for examining whether the methods can benefit this minority group.

\vspace{-0.2cm}
\subsection{Recommendation Datasets}
Widely used recommendation datasets cover movies~\cite{harper2015movielens}, music~\cite{schedl2022lfm}, local businesses through the Yelp Open Dataset~\cite{yelpdata}, check-ins~\cite{cho2011friendship,yang2014modeling}, and news and video feeds~\cite{yuan2022tenrec}. Among the datasets in Table~\ref{tab:datasets}, user attributes, where provided, support demographic comparisons based on characteristics such as gender, age, occupation, or country. Consequently, fairness studies have defined user groups through these demographics or statistics derived from interaction logs, such as activity level~\cite{wang2023survey,li2021user}. However, the datasets in our comparison do not provide labels identifying users with accessibility needs, limiting their inclusion in evaluation and debiasing.

This gap is relevant to location-based services, where venue suitability depends on users' accessibility requirements and those of their companions. 
\citet{mayr2025mindgap} study accessibility on the item side and find that recommenders predict ratings less accurately for venues labeled wheelchair-accessible than for venues with unknown accessibility, but they don't identify users with accessibility needs. User reviews provide complementary evidence, but identifying such users requires contextual analysis beyond keyword matching~\cite{alomar2021needle}. Therefore, \dsname{} combines interaction data from two platforms with user-group labels assigned by three annotators based on review histories and supported by highlighted evidence spans, enabling consistent evaluation for users with accessibility needs.

\begin{table*}[t]
\caption{Comparison with widely used recommendation datasets.
\textmd{Approximate sizes; ``group attributes'' are the user-side attributes available
for group-fairness evaluation, and ``Geo'' indicates item coordinates.}}
\vspace{-0.3cm}
\label{tab:datasets}
\renewcommand{\arraystretch}{0.75}
\begin{tabular}{@{}llllllll@{}}
\toprule
Dataset & Venue & Domain & Users & Interactions & Group attributes & Geo & Accessibility \\
\midrule
MovieLens-1M \cite{harper2015movielens} & TiiS'15 & movies & 6.0K & 1.0M & gender, age, occupation & no & no \\
LFM-2b \cite{schedl2022lfm} & CHIIR'22 & music & 120K & 2.0B & gender, age, country & no & no \\
Yelp Open Dataset \cite{yelpdata} & N/A & local business & 2.0M & 7.0M & none & yes & no \\
Gowalla \cite{cho2011friendship} & KDD'11 & check-ins & 197K & 6.4M & none & yes & no \\
Foursquare NYC+TKY \cite{yang2014modeling} & TSMC'15 & check-ins & 3.4K & 0.8M & none & yes & no \\
Tenrec \cite{yuan2022tenrec} & NeurIPS'22 & news/video feeds & 5.0M & 140M & gender, age & no & no \\
\dsname{} (ours) & -- & hotel, local business & 130K & 1.8M & accessibility (3 annotators) & yes & yes + evidence \\
\bottomrule
\end{tabular}
\vspace{-0.2cm}
\end{table*}

\vspace{-0.2cm}
\section{Preliminaries}
\label{sec:problem}
This section first describes the recommendation task and the metrics for recommendation utility and fairness. Then, we present the three main recommendation paradigms used in our benchmark. Due to the page limit, the representative models of each paradigm are introduced in Appendix \ref{sec:rec-baselines}.

\subsection{Problem Definition}

Let $\mathcal{U}$ and $\mathcal{I}$ denote the user and item sets. Each user $u \in \mathcal{U}$ has a chronologically ordered interaction sequence $S_u = [i_1, i_2, \ldots, i_{n_u}]$ with $i_t \in \mathcal{I}$. Given the observed history $S_u$, the recommender ranks candidate items in $\mathcal{I}$ according to their predicted relevance to the user. 
Specifically, it estimates a preference score $\hat{y}_{u,i}$ for each user-item pair $(u,i)$ and orders the items by these scores, with higher-scoring items placed closer to the top of the ranking.

Users are further partitioned into a group of users with accessibility needs, $\mathcal{U}_{\mathrm{a}}$, and a general group $\mathcal{U}_{\mathrm{g}} = \mathcal{U} \setminus \mathcal{U}_{\mathrm{a}}$. The classification is based on each user's review history. A user belongs to $\mathcal{U}_{\mathrm{a}}$ when their review history contains evidence of a functional accessibility need, use of an assistive device or support, or substantive use or evaluation of an accessibility feature. The evidence may concern the users themselves or their companions. 

\subsection{Performance and Fairness Metrics}

We employ two commonly used recommendation metrics \cite{yu2022graph, he2020lightgcn}, namely Hit Rate (HR@$k$) and Normalized Discounted Cumulative Gain (NDCG@$k$) at $k\in\{10,20\}$.
HR measures whether the held-out item occurs in the top-$k$ list, while NDCG also accounts for its rank, giving greater weight to positions near the top of the list. In both metrics, higher values indicate better recommendation utility.

For each model, we record every user's recommendation list once and compute group statistics from these per-user records. 
Let $r_{u}^{m@k}$ be the per-user metric $m@k$ of user $u$, where $m \in \{\mathrm{HR},\mathrm{NDCG}\}$ and $k \in \{10,20\}$. The utility of group $\mathcal{G}$ is
\begin{equation}
M_{m@k}(\mathcal{G}) = \frac{1}{|\mathcal{G}|}
\sum_{u \in \mathcal{G}} r_{u}^{m@k}.
\end{equation}
Following the performance-gap definition of group fairness \cite{han2024intra, naghiaei2022cpfair, zeng2024fairwithout}, we measure the performance gap as:
\begin{equation}
\Delta_{m@k} = 
M_{m@k}(\mathcal{U}_{\mathrm{a}}) -
M_{m@k}(\mathcal{U}_{\mathrm{g}}).
\label{eq:fairgap}
\end{equation}
A lower $|\Delta_{m@k}|$ indicates greater parity. We retain the signed gap to identify which group is disadvantaged. For example, a negative $\Delta$ means that users in $\mathcal{U}_{\mathrm{a}}$ receive lower utility than those in $\mathcal{U}_{\mathrm{g}}$. Because utility levels differ across datasets and metrics, we also report the relative gap (RG) to normalize the results:
\begin{equation}
  \mathrm{RG}_{m@k} = \frac{\Delta_{m@k}}{M_{m@k}(\mathcal{U}_{\mathrm{g}})}.
  \label{eq:rg}
\end{equation}

\subsection{Recommendation Paradigms}

In our benchmark, we categorize all methods into three main groups according to their recommendation pipelines: general recommendation, sequential recommendation, and generative recommendation. 
For each group, we select representative methods that include classical approaches, widely cited baselines, and recently proposed methods that are particularly relevant to the benchmark.

\subsubsection{General recommendation.}
General recommender systems model user preferences from observed user--item interactions without explicit temporal order.
Given a set of users $\mathcal{U}$ and items $\mathcal{I}$, these methods first learn dense representations for users and items from their interactions and then estimate the preference score between user $u$ and item $i$ as follows:
\begin{equation}
    \hat{y}_{u,i} = \mathbf{e}^T_u \mathbf{e}_i,
\end{equation}
where $\mathbf{e}_u$ and $\mathbf{e}_i$ are the embeddings for $u$ and $i$, respectively.

\subsubsection{Sequential recommendation.}
Sequential recommendation integrates the chronological order of user interactions to capture their evolving preferences and short-term behavioral patterns.
For each user $u$, their interaction history is represented as an ordered sequence
$S_u = [i_1, i_2, \ldots, i_t]$. Given the observed history, the sequential recommender estimates a preference score $\hat{y}_{u,i}$ for each candidate item $i \in \mathcal{I}$ based on the preceding interactions,
\begin{equation}
    \hat{y}_{u,i} = f_\theta(i \mid S_u),
\end{equation}
where $f_\theta$ is a scoring function parameterized by $\theta$.

\subsubsection{Generative recommendation.}
Generative recommendation reformulates recommendation from a candidate-scoring problem into a generation problem.
Instead of independently computing a relevance score for every candidate item, generative recommenders represent items using discrete identifiers, often referred to as semantic IDs~\cite{rajput2023recommender}.
Semantic IDs are typically derived by quantizing and tokenizing textual item representations such as item titles and descriptions.
Formally, an item $i$ is represented by a sequence of discrete codes
$\mathbf{z}_i = [z_i^1, z_i^2, \ldots, z_i^L]$. 
Given a user's interaction history, the model predicts the target item autoregressively as
\begin{equation}
    \hat{y}_{u,i} = \mathbb{P}(\mathbf{z}_i \vert S_u) = \prod_{l=1}^{L}
    \mathbb{P}(z_i^l \vert z_i^{<l}, S_u).
\end{equation}
Items with larger likelihoods are considered more relevant to the user and are ranked accordingly.


\section{The \dsname{} Benchmark}
\label{sec:dataset}

This section describes the construction of \dsname{}. We first introduce the data sources and preparation, then describe candidate screening using the union of LLM and keyword-matching results, followed by human annotation and consensus labeling. Finally, we present the released dataset characteristics.




\subsection{Data Sources and Preparation}
\dsname{} is built from two review platforms with complementary venue domains. We construct regional subsets to keep each item catalog geographically coherent and to support spatial sequential models. Within each region, we apply iterative 5-core filtering \cite{hou2023learning} over users and items, requiring at least five interactions for each retained user and item at this stage. Each interaction includes a timestamp and a rating, and item metadata include venue names and geographic coordinates. Review texts provide the evidence used to annotate accessibility needs.

The Yelp subsets are derived from the Yelp Open Dataset~\cite{yelpdata} and cover local businesses in Pennsylvania (PA) and Florida (FL), including restaurants, shops, and services. Business categories are available as item metadata. The resulting subsets have large item catalogs, with average user interaction histories of 15.6 and 14.7 interactions, respectively.

We independently collect English-based hotel reviews from TripAdvisor for properties in Australia (AU). The gathered reviews were published between January 2013 and February 2026. Compared with the Yelp subsets, TripAdvisor provides a complementary hotel recommendation setting with a smaller item catalog and shorter interaction histories.

Table~\ref{tab:stats} summarizes the datasets and annotation outcomes. Together, these datasets cover different venue domains, catalog sizes, and interaction history lengths, allowing us to examine whether recommendation utility gaps persist across platforms and regions.

\begin{table*}[t]
\caption{\dsname{} statistics and annotation outcomes. \textmd{Every user has at least five interactions; A1--A3 give each annotator's positive ($\mathcal{U}_a$) annotation numbers, and Agree and Cohen's $\kappa$~\cite{cohen1960coefficient} are averaged over the three annotator pairs. PA, FL, and AU stand for Pennsylvania, Florida, and Australia, respectively, and seq is a shorthand for sequence.}}
\vspace{-0.3cm}
\label{tab:stats}
\centering
\begin{adjustbox}{max width=\textwidth}
\setlength{\tabcolsep}{4pt}
\renewcommand{\arraystretch}{0.85}
\begin{tabular}{@{}llrrrr rrrrrr rrrr@{}}
\toprule
 & & & & & \multirow{2}{1.3cm}{Avg.\ seq.\ length} & \multirow{2}{1.1cm}{Users annotated} & \multicolumn{3}{c}{Positive labels given} & & & \multicolumn{2}{c}{Group size} & \multicolumn{2}{c}{Avg.\ seq.\ length} \\
\cmidrule(lr){8-10} \cmidrule(lr){13-14} \cmidrule(lr){15-16}
Platform & Region & Users & Items & Interactions &  & & A1 & A2 & A3 & Agree & $\kappa$ & $\mathcal{U}_{\mathrm{a}}$ & $\mathcal{U}_{\mathrm{g}}$ & $\mathcal{U}_{\mathrm{a}}$ & $\mathcal{U}_{\mathrm{g}}$ \\
\midrule
Yelp & PA & 59{,}276 & 25{,}553 & 923{,}152 & 15.6 & 15{,}313 & 2{,}193 & 1{,}760 & 1{,}604 & 94.3\% & 0.731 & 2{,}006 & 57{,}270 & 43.2 & 14.6 \\
Yelp & FL & 42{,}030 & 18{,}936 & 617{,}635 & 14.7 & 9{,}786 & 1{,}747 & 1{,}097 & 1{,}103 & 91.2\% & 0.614 & 1{,}412 & 40{,}618 & 44.6 & 13.7 \\
TripAdvisor & AU & 28{,}855 & 2{,}989 & 224{,}689 & 7.8 & 20{,}819 & 2{,}187 & 1{,}304 & 2{,}197 & 96.5\% & 0.778 & 2{,}104 & 26{,}751 & 10.2 & 7.6 \\
\bottomrule
\end{tabular}
\end{adjustbox}
\vspace{-0.3cm}
\end{table*}

\vspace{-0.2cm}
\subsection{Candidate Filtering}
\label{sec:candidate-filtering}

To reduce the annotation workload while retaining users who may have accessibility needs, we screen review histories using keyword matching and an LLM. These two methods produce separate candidate sets, whose union is passed to human annotation. While keyword matching offers a high-precision selection, the LLM complements it with a recall-oriented setup to ensure we retain as many plausible users for $\mathcal{U}_a$ as possible in its candidate set, considering the marginalized nature of this user group.

For keyword matching, we curate accessibility-related terms and phrases covering accessibility needs, assistive devices and support, and accessibility features. Examples include wheelchairs, walkers, guide dogs, ramps, grab bars, and roll-in showers. The list also includes terms associated with temporary accessibility needs, such as injury or surgery. We match these terms using word boundaries within each user's reviews and retain users with at least one match. As the list contains around 900 words, we provide the list in the open-source repository instead of enumerating them all in the appendix.

For LLM screening, we use Qwen2.5-14B-Instruct \cite{yang2024qwen2} to assess users' review histories. The model is instructed to retain uncertain cases and returns a binary screening decision with a short justification (Appendix~\ref{app:llm-prompt}). Long histories are divided into chunks, and a user is retained if any chunk receives a positive decision. Users identified by either keyword matching or the LLM enter the annotation pool.

Both the keyword list and LLM prompt are refined with a manually annotated hold-out set, before they are finalized and used for screening the full user collection. This hold-out set consists of 1{,}000 users randomly sampled from TripAdvisor AU. Manual annotation identifies 70 users with accessibility needs in this sampled set. Table~\ref{tab:screening-cm} demonstrates the performance of the officially adopted screening method, showing a high recall of 0.986 which aligns with our emphasis on minimizing false negatives. We apply the screening process to the full user catalog, and provide the union of their candidate sets to human annotators for review. 





\begin{table}[t]
  \caption{Confusion matrices on 1{,}000 randomly sampled AU users (70 positives) for the two screening filters and their union (ours). \textmd{Green marks the true positives found and red marks the false positives (i.e., numbers of $\mathcal{U}_a$ cases missed).}}
  \vspace{-0.4cm}
  \captionsetup{position=bottom}
  \setlength{\tabcolsep}{5pt}
  \renewcommand{\arraystretch}{0.85}
  \begin{tabular*}{\columnwidth}{@{\extracolsep{\fill}}lcccccc@{}}
    \toprule
     & \multicolumn{2}{c}{LLM} & \multicolumn{2}{c}{Keywords} & \multicolumn{2}{c}{Union} \\
    \cmidrule(lr){2-3} \cmidrule(lr){4-5} \cmidrule(lr){6-7}
     & Pos. & Neg. & Pos. & Neg. & Pos. & Neg. \\
    \midrule
    True  & \cellcolor{ForestGreen!25}64 & 327 & \cellcolor{ForestGreen!25}64 & 681 & \cellcolor{ForestGreen!25}69 & 284 \\
    False & 603 & \cellcolor{BrickRed!25}6 & 249 & \cellcolor{BrickRed!25}6 & 646 & \cellcolor{BrickRed!25}1 \\
    \midrule
    Recall & \multicolumn{2}{c}{0.914} & \multicolumn{2}{c}{0.914} & \multicolumn{2}{c}{\textbf{0.986}} \\
    \bottomrule
  \end{tabular*}
  \label{tab:screening-cm}
  \vspace{-0.2cm}
\end{table}


\subsection{Annotation and Consensus}
\label{sec:annotation-and-consensus}
Three English-speaking human annotators assess candidate users at the user level using their complete review histories and a shared annotation guideline. As each candidate user is judged on the entire review history, the annotation process takes approximately 1,050 hours of combined effort from the three annotators. Qualifying evidence includes the user's own accessibility needs, a companion's accessibility needs, or substantive attention to accessibility features. In review texts, such evidence takes the form of functional needs, assistive devices or support, or meaningful descriptions and evaluations of accessibility features.

Each positive label is supported by at least one highlighted evidence span in the user's review history. Inclusion in the group of users with accessibility needs, $\mathcal{U}_{\mathrm{a}}$, requires positive judgments from at least two annotators. The general group comprises all remaining benchmark users, $\mathcal{U}_{\mathrm{g}} = \mathcal{U} \setminus \mathcal{U}_{\mathrm{a}}$, and does not imply an absence of accessibility needs. Table~\ref{tab:stats} summarizes annotation outcomes and consensus group sizes within the benchmark population. 

\vspace{-0.3cm}
\subsection{Dataset Details}
\label{sec:dataset-details}
For Yelp PA and FL, whose reviews come from the Yelp Open Dataset~\cite{yelpdata}, we release the user-group labels, keyed by the original Yelp user and review identifiers so that they can be linked with the original dataset. For TripAdvisor AU, we release additional files in order to make it consistent with Yelp's format. The released files are summarized below: 
\begin{enumerate}[noitemsep,topsep=0pt,leftmargin=*]
    \item \textbf{Interactions (TripAdvisor AU).} One record per review, containing the user and item identifiers, the rating, the trip type (e.g., couples, family, or business), the stay date as a Unix timestamp at monthly resolution, as well as the training, validation, and test split following the evaluation protocol in Section~\ref{sec:setup}.
    \item \textbf{Item metadata (TripAdvisor AU).} Item identifiers, hotel names, geographic coordinates, city, and state.
    \item \textbf{User group labels (Yelp PA, Yelp FL, and TripAdvisor AU).} One record per user, containing the user identifier, source dataset, region, and a binary label for users with accessibility needs ($1$) or the general group ($0$), assigned according to the consensus rule in Section~\ref{sec:annotation-and-consensus}. Records with label~1 also list the highlighted evidence spans, each linked to the review that contains it. Appendix~\ref{app:data-format} shows example records.
\end{enumerate}

\vspace{-0.2cm}
\section{Experiment Settings}
\label{sec:setup}

We compare the three recommendation paradigms under a common evaluation protocol. Interactions are ordered chronologically, with the last interaction reserved for testing, the second-to-last for validation, and the remaining prefix used for training. We retain users whose test item does not appear in their preceding interaction history, and we train and evaluate the models on this user population. The retained users keep their complete interaction histories, and the regional item catalogs remain unchanged. 

\vspace{-0.3cm}
\subsection{Baselines}

We select representative models from each recommendation paradigm, including established baselines and recent approaches:
\begin{itemize}[noitemsep,leftmargin=*,topsep=1pt]
    \item \textbf{General collaborative filtering:} MF-BPR~\cite{rendle2012bpr}, LightGCN~\cite{he2020lightgcn}, SGL~\cite{wu2021self}, and SimGCL~\cite{yu2022graph}.
    \item \textbf{Sequential recommendation:} FPMC~\cite{rendle2010factorizing}, GRU4Rec~\cite{hidasi2015session}, SASRec~\cite{kang2018self}, DuoRec~\cite{qiu2022contrastive}, BSARec~\cite{shin2024attentive}, HSTU~\cite{zhai2024actions}, and LRURec~\cite{yue2024linear}, together with the next-POI models LSTPM~\cite{sun2020go} and GeoSAN~\cite{lian2020geography}.
    \item \textbf{Generative recommendation:} VQ-Rec~\cite{hou2023learning}, TIGER~\cite{rajput2023recommender}, LETTER~\cite{wang2024learnable}, and RPG~\cite{hou2025generating}.
    \item \textbf{Debiasing methods:} inverse propensity weighting (IPW)~\cite{liang2016causal}, fairness regularization (Reg)~\cite{yao2017beyond}, S-DRO~\cite{sagawa2019distributionally,wen2022distributionally}, In-UCDS~\cite{han2023processing}, and user-oriented fairness re-ranking (UFR)~\cite{li2021user}.
\end{itemize}

We adapt the debiasing methods to $\mathcal{U}_{\mathrm{a}}$ and $\mathcal{U}_{\mathrm{g}}$ and evaluate them on six representative backbones, with LightGCN and SGL representing general collaborative filtering, SASRec and LRURec representing sequential recommendation, and TIGER and RPG representing generative recommendation.

\subsection{Implementation Details}
All models are trained and evaluated on the same regional user populations based on RecBole~\cite{recbole,recbole2.0} implementation. General collaborative filtering models use user and item IDs without sequence order. Sequential models receive item-ID sequences; time-aware and spatial variants additionally receive interaction timestamps and item coordinates. For the semantic-ID-based models, we construct one text field per item. Yelp items use the business name, categories, city, and state, while TripAdvisor items use the hotel name, city, and state because category information is unavailable. Review text is not provided to the recommendation models, and group labels are used only when required by the debiasing methods evaluated in RQ3. We follow the hyperparameter settings recommended in the original papers and their accompanying implementations. 
We train each model three times and report the mean results.
Appendix \ref{sec:fairness-hyperparam} provides the hyperparameter search ranges for debiasing methods.

\section{Experiment Results}
\label{sec:results}

\subsection{RQ1. Recommendation Performance by User Group}
\label{sec:rq1}
\begin{table*}[t]
    \centering
    \caption{Mean HR@10 and NDCG@10 (\%) of all users ($\mathcal{U}$), users with accessibility needs ($\mathcal{U}_{\mathrm{a}}$) and general users ($\mathcal{U}_{\mathrm{g}}$). \textmd{RG is the relative gap (Eq.~\ref{eq:rg}). The best and second-best results in each column are highlighted in \textbf{bold} and with \underline{underline}, respectively.}}
    \vspace{-0.3cm}
    \label{tab:rq1-results-mean}
    \begin{adjustbox}{max width=\textwidth}
    \setlength{\tabcolsep}{1.5pt}
    \renewcommand{\arraystretch}{0.9}
    \begin{tabular}{ll cccccccc cccccccc cccccccc}
    \toprule
          \multirow{3}{*}{Category} & \multirow{3}{*}{Model} & \multicolumn{8}{c}{Yelp PA} & \multicolumn{8}{c}{Yelp FL} & \multicolumn{8}{c}{TripAdvisor AU} \\
         \cmidrule(lr){3-10} \cmidrule(lr){11-18} \cmidrule(lr){19-26}
         & & \multicolumn{4}{c}{HR (\%)} & \multicolumn{4}{c}{NDCG (\%)} & \multicolumn{4}{c}{HR (\%)} & \multicolumn{4}{c}{NDCG (\%)} & \multicolumn{4}{c}{HR (\%)} & \multicolumn{4}{c}{NDCG (\%)} \\
         \cmidrule(lr){3-6} \cmidrule(lr){7-10} \cmidrule(lr){11-14}
         \cmidrule(lr){15-18} \cmidrule(lr){19-22} \cmidrule(lr){23-26}
         & & $\mathcal{U}$ & $\mathcal{U}_{\mathrm{a}}$ & $\mathcal{U}_{\mathrm{g}}$ & RG (\%) & $\mathcal{U}$ & $\mathcal{U}_{\mathrm{a}}$ & $\mathcal{U}_{\mathrm{g}}$ & RG (\%) & $\mathcal{U}$ & $\mathcal{U}_{\mathrm{a}}$ & $\mathcal{U}_{\mathrm{g}}$ & RG (\%) & $\mathcal{U}$ & $\mathcal{U}_{\mathrm{a}}$ & $\mathcal{U}_{\mathrm{g}}$ & RG (\%) & $\mathcal{U}$ & $\mathcal{U}_{\mathrm{a}}$ & $\mathcal{U}_{\mathrm{g}}$ & RG (\%) & $\mathcal{U}$ & $\mathcal{U}_{\mathrm{a}}$ & $\mathcal{U}_{\mathrm{g}}$ & RG (\%) \\
         \midrule
         \multirow{4}{*}{General}
         & MF-BPR & 2.63 & 1.51 & 2.67 & -43.5 & 1.21 & 0.76 & 1.23 & -38.5
         & 3.02 & 1.42 & 3.08 & -54.3 & 1.40 & 0.63 & 1.42 & -55.7
         & 2.58 & 2.41 & 2.59 & -6.7 & 0.95 & 0.92 & 0.95 & -3.1 \\
         & LightGCN & 3.21 & 2.24 & 3.24 & -30.8 & 1.55 & 1.16 & 1.56 & -26.0
         & 3.67 & 2.00 & 3.73 & -46.2 & 1.78 & 1.02 & 1.80 & -43.1
         & 4.00 & 3.61 & 4.03 & -10.5 & 1.63 & 1.44 & 1.64 & -12.5 \\
         & SGL & 3.24 & 2.39 & 3.27 & -26.7 & 1.52 & 1.18 & 1.53 & -22.8
         & 3.60 & 2.22 & 3.64 & -39.4 & 1.67 & 1.05 & 1.69 & -38.4
         & 4.06 & 3.96 & 4.07 & -2.6 & 1.62 & 1.56 & 1.62 & -4.0 \\
         & SimGCL & 3.41 & 2.32 & 3.45 & -32.6 & 1.57 & 1.16 & 1.58 & -26.6
         & 3.56 & 1.93 & 3.61 & -46.4 & 1.59 & 0.86 & 1.62 & -46.6
         & 2.56 & 2.41 & 2.57 & -6.7 & 0.98 & 0.93 & 0.98 & -5.2 \\
         \midrule
         \multirow{9}{*}{Sequential}
         & FPMC & 2.50 & 1.68 & 2.53 & -33.8 & 1.22 & 0.86 & 1.23 & -30.4
         & 2.84 & 1.77 & 2.87 & -38.5 & 1.34 & 0.76 & 1.36 & -44.2
         & 3.97 & 3.26 & 4.02 & -18.9 & 1.59 & 1.33 & 1.61 & -17.8 \\
         & SASRec & 2.70 & 1.87 & 2.73 & -31.1 & 1.15 & 0.78 & 1.16 & -32.7
         & 2.84 & 2.00 & 2.87 & -30.1 & 1.18 & 0.77 & 1.19 & -35.4
         & 5.58 & 5.04 & 5.62 & -10.4 & 2.31 & 2.03 & 2.33 & -13.0 \\
         & LSTPM & 2.77 & 1.94 & 2.80 & -30.6 & 1.41 & 0.94 & 1.43 & -34.1
         & 2.98 & 1.82 & 3.02 & -39.8 & 1.48 & 0.97 & 1.50 & -34.8
         & 5.84 & 5.37 & 5.88 & -8.5 & 2.87 & 2.58 & 2.89 & -10.9 \\
         & GRU4Rec & 4.42 & 3.32 & 4.46 & -25.6 & 2.18 & \textbf{1.65} & 2.20 & -25.2
         & 4.78 & \underline{3.80} & 4.81 & -21.1 & 2.33 & \underline{1.83} & 2.34 & -22.0
         & 6.56 & 5.88 & 6.61 & -11.2 & 3.14 & 2.72 & 3.17 & -14.3 \\
         & HSTU & 4.49 & \underline{3.41} & 4.53 & -24.8 & 2.05 & \underline{1.62} & 2.07 & -21.6
         & 4.76 & 3.16 & 4.81 & -34.3 & 2.10 & 1.38 & 2.12 & -34.9
         & \underline{7.72} & \underline{6.77} & \underline{7.79} & -13.2 & 3.44 & \underline{3.05} & 3.47 & -12.1 \\
         & GeoSAN & 4.62 & 2.97 & 4.67 & -36.4 & \textbf{2.26} & 1.49 & \textbf{2.28} & -35.0
         & 5.05 & 3.73 & 5.10 & -26.9 & \textbf{2.48} & 1.76 & \textbf{2.51} & -29.8
         & 7.24 & 6.49 & 7.30 & -11.0 & 3.43 & \textbf{3.14} & 3.46 & -9.1 \\
         & BSARec & 4.62 & 3.06 & 4.68 & -34.7 & 2.14 & 1.42 & 2.17 & -34.6
         & 4.95 & 3.19 & 5.01 & -36.4 & 2.21 & 1.47 & 2.24 & -34.2
         & 7.45 & 6.68 & 7.51 & -11.0 & 3.26 & 2.90 & 3.29 & -12.0 \\
         & LRURec & \underline{4.68} & 3.27 & \underline{4.73} & -30.8 & 2.11 & 1.49 & 2.13 & -29.7
         & 5.07 & 3.33 & 5.13 & -35.1 & 2.21 & 1.45 & 2.24 & -35.2
         & 7.57 & 6.75 & 7.64 & -11.6 & 3.38 & 2.93 & 3.41 & -14.1 \\
         & DuoRec & \textbf{4.84} & \textbf{3.54} & \textbf{4.89} & -27.5 & 2.22 & 1.52 & 2.24 & -32.4
         & \textbf{5.26} & 3.73 & \textbf{5.31} & -29.8 & 2.34 & 1.65 & 2.37 & -30.1
         & \textbf{7.81} & \textbf{6.89} & \textbf{7.88} & -12.5 & \underline{3.46} & 3.03 & \underline{3.50} & -13.3 \\
         \midrule
         \multirow{4}{*}{Generative}
         & TIGER & 3.39 & 2.64 & 3.41 & -22.7 & 1.71 & 1.38 & 1.72 & -19.9
         & 3.60 & 2.38 & 3.64 & -34.6 & 1.78 & 1.17 & 1.80 & -35.3
         & 4.81 & 4.01 & 4.87 & -17.7 & 2.28 & 1.83 & 2.32 & -21.4 \\
         & LETTER & 3.93 & 2.74 & 3.97 & -30.9 & 1.97 & 1.42 & 1.99 & -28.7
         & 3.66 & 2.45 & 3.70 & -34.0 & 1.78 & 1.16 & 1.80 & -35.5
         & 4.14 & 3.53 & 4.19 & -15.2 & 1.91 & 1.61 & 1.94 & -16.5 \\
         & RPG & 4.33 & 3.32 & 4.37 & -23.9 & \underline{2.24} & 1.56 & \underline{2.26} & -31.1
         & 4.82 & 3.64 & 4.86 & -25.2 & \underline{2.41} & \textbf{1.84} & \underline{2.43} & -24.3
         & 7.16 & 5.85 & 7.26 & -19.5 & \textbf{3.53} & 2.76 & \textbf{3.59} & -23.3 \\
         & VQ-Rec & 4.55 & 3.32 & 4.59 & -27.7 & 2.00 & 1.43 & 2.02 & -29.4
         & \underline{5.18} & \textbf{3.99} & \underline{5.22} & -23.6 & 2.19 & 1.70 & 2.20 & -22.9
         & 7.46 & 6.42 & 7.54 & -15.0 & 3.20 & 2.73 & 3.23 & -15.5 \\
         \bottomrule
    \end{tabular}
    \end{adjustbox}
\end{table*}

We compare the performance of all benchmark models between users with accessibility needs ($\mathcal{U}_{\mathrm{a}}$) and general users ($\mathcal{U}_{\mathrm{g}}$). Table~\ref{tab:rq1-results-mean} reports HR@10 and NDCG@10 for both groups and all users ($\mathcal{U}$).

On average, sequential models perform best, with DuoRec achieving the highest HR@10 across all three datasets, while general collaborative filtering models perform worst, with substantial variation within paradigms. Generative models are competitive, and RPG reaches the best NDCG@10 on TripAdvisor. However, these semantic-ID-based models, whose IDs are built from textual features, bring no consistent gain over ID-based sequential models. Spatial input helps only partly, as GeoSAN is among the best models on Yelp but falls behind several sequential models on TripAdvisor, where consecutive venues are usually far apart.

All models serve $\mathcal{U}_{\mathrm{a}}$ worse than $\mathcal{U}_{\mathrm{g}}$, with a negative relative gap for every model, dataset, and metric, and the same holds for HR@20 and NDCG@20 (Appendix~\ref{app:rq1-k20}). This holds even though these users have longer interaction histories on all three datasets, so more interaction data does not translate into better recommendations for them. The gap is large on Yelp and smaller on TripAdvisor, where general models show the smallest gap but also the lowest accuracy. Thus, a small performance gap alone is insufficient as an evaluation target. 


\obsbox{All models serve users with accessibility needs worse than general users despite their longer interaction histories, and the performance gap is larger on Yelp than on TripAdvisor. On TripAdvisor, general models show the smallest gap but also the lowest accuracy. Sequential and generative models serve these users best, while general collaborative filtering models serve them worst.}

\subsection{RQ2. Paradigm Differences in Serving Users with Accessibility Needs}
\label{sec:rq2}

\begin{figure}[t]
  \centering
  \vspace{-0.2cm}
  \includegraphics[width=\linewidth]{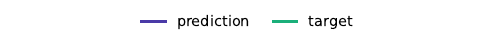}

  \vspace{-0.15cm}
  \subcaptionbox{Yelp PA}{%
    \includegraphics[height=3.2cm]{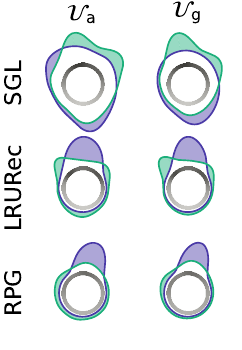}
    \vspace{-0.15cm}
  }
  \subcaptionbox{Yelp FL}{%
    \includegraphics[height=3.2cm]{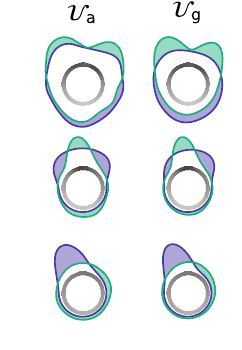}
    \vspace{-0.15cm}
  }
  \subcaptionbox{TripAdvisor AU}{%
    \hspace{0.1cm}
    \includegraphics[height=3.2cm]{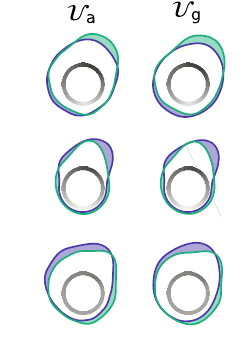}
    \vspace{-0.15cm}
  }
  \vspace{-0.3cm}
  \caption{User embeddings and next venues of users with accessibility needs ($\mathcal{U}_{\mathrm{a}}$) and general users ($\mathcal{U}_{\mathrm{g}}$). \textmd{Inner circles represent the item embeddings. The item's popularity is indicated by how dark it is. The most popular items are at the top. The purple and green outer contours indicate the distribution of prediction and target embeddings, respectively.}}
  \label{rq2:fig:rings}
  \vspace{-0.3cm}
\end{figure}


This section examines factors associated with the performance gap through the representations learned by the models and the interaction patterns of the two user groups.

\textit{Learned representations.} We analyze one representative model per paradigm, namely SGL~\cite{wu2021self}, LRURec~\cite{yue2024linear}, and RPG~\cite{hou2025generating}. For SGL, $\mathbf{e}_u$ and $\mathbf{e}_i$ are the propagated user and item embeddings. For LRURec, $\mathbf{e}_u$ is the encoder output and $\mathbf{e}_i$ the item embedding. For RPG, $\mathbf{e}_u$ is the last decoder state and $\mathbf{e}_i$ the mean of the semantic-ID token embeddings of item $i$, so the view is approximate for RPG, which scores items through these tokens. We project the mean-centered item embeddings onto their first two principal components and map each venue to the angle of its projection on a circle. 
We then visualize the user embeddings in the same 2D space. 
For each user group $\mathcal{G}$, we smooth the angles with a von Mises kernel~\cite{mardia2009directional}:
\begin{equation}
f_{\mathcal{G}}(\theta) \propto \sum_{u \in \mathcal{G}} \exp\big(\kappa \cos(\theta - \theta_u)\big),
\end{equation}
with $\kappa = 25$, normalized to integrate to one, and compute a second density for the same users from the angles of their target items. 
Figure~\ref{rq2:fig:rings} shows the distributions of model prediction and target item embeddings for both $\mathcal{U}_{\mathrm{a}}$ and $\mathcal{U}_{\mathrm{g}}$. The inner circle shades each direction by the average number of past visits of the venues there on a log scale, and each circle is rotated so that the most visited venues are at the top.

Across all models, the curves for $\mathcal{U}_a$ and $\mathcal{U}_g$ follow similar directions but differ in their magnitude around popular venues. 
While general users prefer popular venues, users with accessibility needs select a more dispersed set of less popular venues, where all models perform worse.
The models partially capture this difference by orienting the embeddings of users with accessibility needs toward less popular venues. However, this tendency is often more pronounced in the model predictions than in the actual target distributions.

\begin{figure}[t]
  \centering
  \vspace{-0.3cm}
  \begin{tikzpicture}
\begin{axis}[
    hide axis,
    width=0.98\linewidth,
    height=3.5cm,
    xmin=0, xmax=1,
    ymin=0, ymax=1,
    legend columns=4,
    legend style={
        font=\scriptsize,
        draw=none,
        fill=none,
        at={(0.5,1.02)},
        anchor=south,
        /tikz/every even column/.append style={column sep=5pt},
    },
]

\addlegendimage{
    ybar, ybar legend,
    fill=BurntOrange,
    draw=BurntOrange,
}
\addlegendentry{Shared Patterns}

\addlegendimage{
    ybar, ybar legend,
    fill=ForestGreen,
    draw=ForestGreen,
}
\addlegendentry{Other Patterns}

\addlegendimage{
    legend image code/.code={
        \draw[RoyalBlue, solid, thick]
            (0cm,0cm) -- (0.3cm,0cm);
    },
}
\addlegendentry{$\mathcal{U}_g$}

\addlegendimage{
    legend image code/.code={
        \draw[BrickRed, solid, thick]
            (0cm,0cm) -- (0.3cm,0cm);
    },
}
\addlegendentry{$\mathcal{U}_a$}

\end{axis}

\begin{axis}[
    width=0.98\linewidth, height=3.5cm,
    ybar, bar width=6pt,
    xmin=0.3, xmax=11.7,
    ymin=0, ymax=25, ytick={0,5,10,15,20},
    ylabel={HR@10 (\%)},
    xtick={1,2,3,5,6,7,9,10,11},
    xticklabels={
        SGL,LRU,RPG,
        SGL,LRU,RPG,
        SGL,LRU,RPG
    },
    tick label style={font=\scriptsize},
    label style={font=\small},
    every node near coord/.append style={font=\scriptsize, yshift=1pt},
    yticklabel style={align=left},
    axis y line*=left,
    legend style={
        font=\scriptsize,
        draw=none,
        fill=none,
        at={(0.5,1.1)},
        anchor=south,
        /tikz/every even column/.append style={column sep=5pt}
    },
    legend columns=3,
    clip=false,
]




\addplot+[color=BurntOrange] coordinates {
    (1, 7.86527) (2, 10.9969) (3, 10.7067) 
    (5, 8.67221) (6, 11.8517) (7, 11.6247) 
    (9, 8.84742) (10, 16.4281) (11, 15.5618) 
};

\addplot+[color=ForestGreen] coordinates {
    (1, 0.566009) (2, 1.03709) (3, 0.65029)
    (5, 0.468852) (6, 0.892869) (7, 0.631541)
    (9, 0.77302) (10, 1.50126) (11, 1.4039)
};

\node[anchor=north, font=\scriptsize]
    at (axis description cs:0.15,-0.19) {PA};

\node[anchor=north, font=\scriptsize]
    at (axis description cs:0.50,-0.19) {FL};

\node[anchor=north, font=\scriptsize]
    at (axis description cs:0.85,-0.19) {AU};

\node[anchor=north, font=\small]
    at (axis description cs:0.5,-0.3) {Dataset};

\end{axis}

\begin{axis}[
    width=0.98\linewidth, height=3.5cm,
    axis x line=none, 
    ymin=0, ymax=50,
    ytick={0,10,20,30,40,50},
    axis y line*=right,
    ylabel={Users (\%)},
    symbolic x coords={PA,FL,AU},
    tick label style={font=\scriptsize},
    label style={font=\small},
    enlarge x limits=0.23,
    nodes near coords,
    every node near coord/.append style={
        font=\scriptsize, 
        yshift=1pt,xshift=2pt,color=black,
        /pgf/number format/fixed,
        /pgf/number format/precision=0
    },
    yticklabel style={align=right},
]
\addplot+[
    color=RoyalBlue,
    mark options={fill=RoyalBlue, draw=RoyalBlue},,
    xshift=3pt
] coordinates {(PA,36.9897) (FL,38.4042)  (AU,40.8209)}; 

\addplot+[
    color=BrickRed,
    mark options={fill=BrickRed, draw=BrickRed},
    xshift=3pt,
    every node near coord/.append style={
        anchor=north east,
        xshift=4pt,
        yshift=-1pt
    }
] coordinates {(PA,25.8724) (FL,29.0368) (AU,38.7833)};
\end{axis}
\end{tikzpicture}
  \vspace{-0.8cm}
  \caption{Ratio of test interactions following shared patterns for $\mathcal{U}_{\mathrm{g}}$ and $\mathcal{U}_{\mathrm{a}}$, and HR@10 (\%) on shared and other patterns. 
  }
  \label{rq2:fig:patterns}
  \vspace{-0.3cm}
\end{figure}
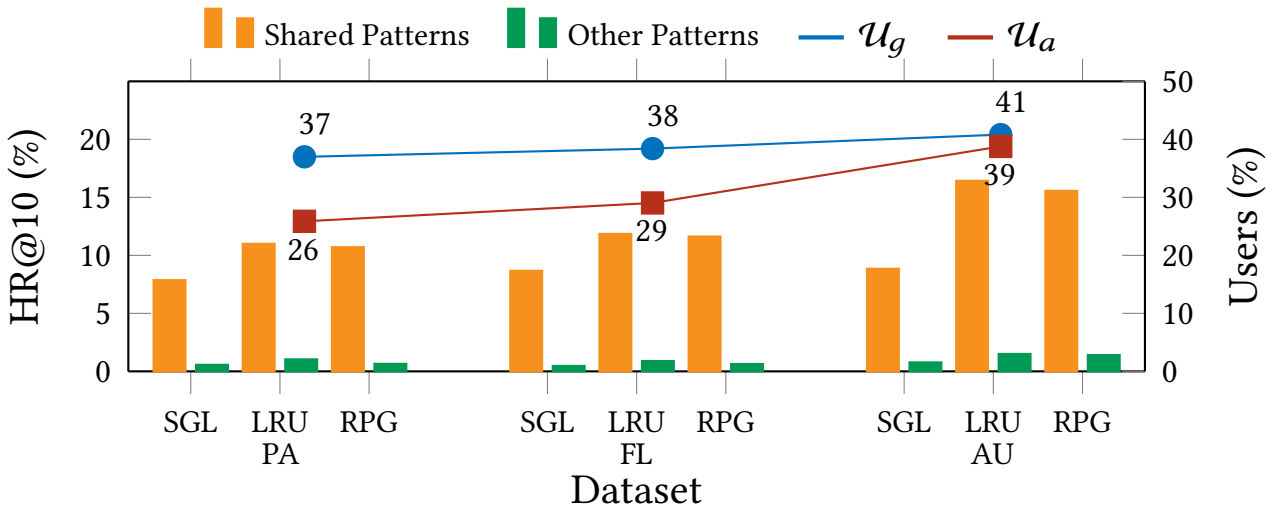

\textit{Interaction patterns.} 
This section examines how temporal information affects model predictions. We employ a rule-based method~\cite{yin2024dataset, yap2012effective} to mine shared patterns. Specifically, we extract ordered item pairs occurring within a sliding window of size $\alpha$ and consider a pattern \textbf{shared} if it appears in at least two users' histories. Appendix \ref{sec:shared-pattern-examples} provides the formal definition and an example. Due to differences in sequence length distributions, we set $\alpha$ to 5 for TripAdvisor and 10 for Yelp. We then identify test interactions that belong to shared patterns and compare their proportion and HR@10 with those of other interactions.
Figure~\ref{rq2:fig:patterns} shows the proportion of shared test transitions in $\mathcal{U}_{\mathrm{a}}$ and $\mathcal{U}_{\mathrm{g}}$, along with model performance on shared and non-shared patterns.
Shared transitions consistently have higher HR@10 across all models, especially LRURec and RPG, which explicitly model the order of interactions. 
However, users with accessibility needs follow shared patterns less often, which limits the benefits they derive.
One possible explanation is that accessibility needs restrict venue choices, leading to more visits to less popular locations. 
The performance gap narrows when the comparison is made within the same transition type, suggesting that differences in pattern composition partly explain the disparity, as seen on TripAdvisor AU, where the two user groups have the most similar proportions of shared transitions and the smallest gap.

\obsbox{Embedding visualization shows similar results for the three paradigms. On Yelp, all three struggle with rarely visited venues that users with accessibility needs tend to select. 
The paradigms differ in how they rely on shared patterns, that is, transitions that other users also made. 
Sequential and generative models owe most of their accuracy advantage to such transitions. Yet users with accessibility needs consistently make them less often, leading to large performance gaps.}



\begin{figure*}[t]
\centering
\includegraphics[width=0.9\textwidth]{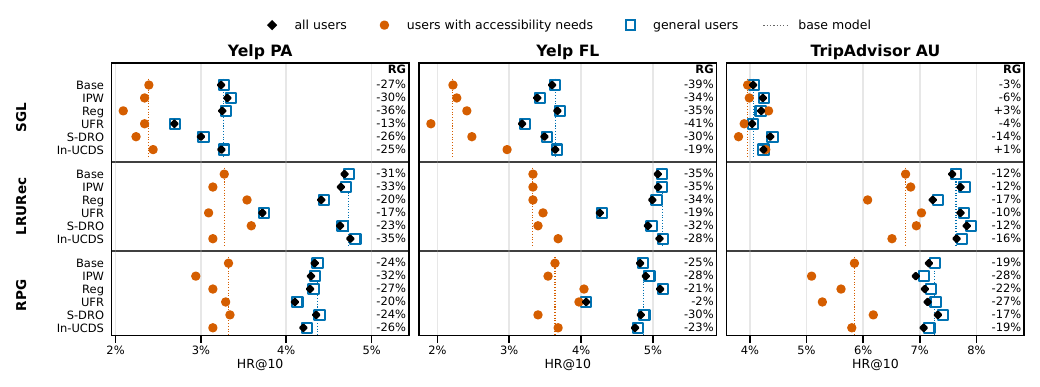}
\vspace{-0.65cm}
\caption{Debiasing methods on SGL, LRURec, and RPG across the three datasets. \textmd{The dotted lines mark the base model's performance on $\mathcal{U}_{\mathrm{a}}$ and $\mathcal{U}_{\mathrm{g}}$. RG is the relative gap (Eq.~\ref{eq:rg}).}}
\label{rq3:fig:results}
\end{figure*}

\begin{figure}[t]
  \centering
  \includegraphics[width=0.85\columnwidth]{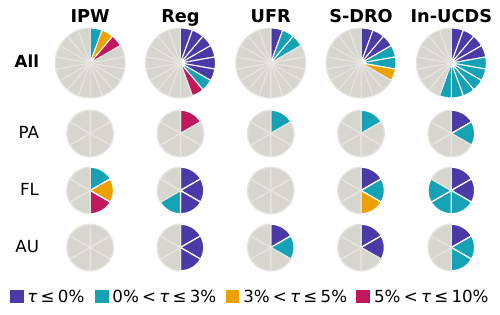}
  \vspace{-0.3cm}
  \caption{Success of each debiasing method. \textmd{Each slice represents one backbone-dataset combination. Colored slices indicate successful cases. 
  Gray slices indicate unsuccessful cases.}}
  \vspace{-0.4cm}
  \label{rq3:fig:success}
\end{figure}

\vspace{-0.2cm}
\subsection{RQ3. Enhancing Representations with Debiasing Methods}
\label{sec:rq3}
\newcommand{\best}[1]{{\color{ForestGreen} #1}}



Figure~\ref{rq3:fig:results} and Appendix~\ref{app:rq3-backbones} show HR@10 of $\mathcal{U}$, $\mathcal{U}_{\mathrm{a}}$, and $\mathcal{U}_{\mathrm{g}}$ for each backbone and method. Compared with the base model, most methods only slightly change the accuracy for users with accessibility needs relative to the gap size. As a result, these users still receive worse recommendations than general users for almost every backbone and method. 
We evaluate the effectiveness of debiasing methods in (1) improving recommendation accuracy for $\mathcal{U}_{\mathrm{a}}$ and (2) narrowing $|\Delta|$, while (3) limiting the HR@10 reduction for $\mathcal{U}_{\mathrm{g}}$ to $\tau$, where $\tau$ is defined as the percentage of accuracy drop on $\mathcal{U}_{\mathrm{g}}$. As HR@10 and NDCG@10 share the same trend, we stick to HR@10 as the accuracy measure in this analysis for consistency. Intuitively, a method satisfying all three criteria is considered successful. As no standard threshold exists, we vary $\tau$ from 0\% to 10\%. 

Figure~\ref{rq3:fig:success} presents the experimental results. In-UCDS is the most effective method overall, frequently improving HR@10 for $\mathcal{U}_a$ while preserving accuracy for $\mathcal{U}_g$, particularly on Yelp FL. Reg ranks second and performs well under the strictest tolerance ($\tau \leq 0\%$). In contrast, S-DRO and IPW produce limited improvements, with IPW often widening the gap. Although UFR narrows the gap in most settings, it rarely meets the success criteria, as the gap reduction comes at the expense of general users' accuracy rather than from improvements for $\mathcal{U}_a$. 

The most effective method depends on the paradigm. In-UCDS works best for general and sequential backbones, whereas Reg works best for generative backbones. The debiasing methods help most often on Yelp FL and least often on Yelp PA. On TripAdvisor, Reg and S-DRO succeed for three and two backbones, respectively, without lowering the accuracy of general users. On TripAdvisor, the general backbones keep the smallest gap, and some methods even close it, but their overall accuracy stays below that of the stronger sequential and generative backbones. As in RQ1, a small fairness gap is only valuable when it comes with accurate recommendations.

\obsbox{No method succeeds consistently across all settings. In-UCDS succeeds most often, particularly for general and sequential models, while Reg is most effective for generative models. Successes are most frequent on Yelp FL and rare on Yelp PA. UFR narrows the gap primarily by lowering the accuracy of general users, and thus of all users.}

\vspace{-0.2cm}
\section{Conclusion and Future Work}
\label{sec:conclusion}

This paper presented \dsname{}, a dataset and benchmark for examining how well recommenders serve users with accessibility needs, with each identified user supported by evidence from their own reviews. Despite having longer interaction histories, these users receive lower recommendation quality than general users across all evaluated models. This disparity is associated with their next-venue choices and with how rarely their interaction transitions are shared by other users. The evaluated debiasing methods do not consistently narrow the gap across models and datasets, and some reductions come at the expense of recommendation quality for general users.

Beyond these findings, \dsname{} provides a foundation for several directions of future research. First, its labels and associated review spans offer resources for training and evaluating automated pipelines that identify users with accessibility needs. Accessibility features discussed in these spans can help ground recommendation explanations. Second, given the role of next-venue choices and interaction transitions in the observed disparity, the benchmark supports the development of recommenders that better account for less popular venues and long-tail transition patterns closely associated with this marginalized user group. Third, because users with accessibility needs are active yet poorly served, our findings further motivate fairness methods tailored to this group, extending research on user-side fairness beyond disparities associated with limited interaction histories. More broadly, we hope that \dsname{} encourages the community to report recommendation quality for users with accessibility needs alongside overall accuracy.



% ...

\bibliographystyle{ACM-Reference-Format}
\bibliography{sigconf}

\appendix



\section{Recommendation Baselines}
\label{sec:rec-baselines}

\noindent \textbf{General Collaborative Filtering.} Classical approaches such as MF-BPR \cite{rendle2012bpr} directly learn latent user and item representations, while LightGCN \cite{he2020lightgcn} propagates collaborative signals over the interaction graph.
Later, SGL \cite{wu2021self} and SimGCL \cite{yu2022graph} further incorporate contrastive learning to alleviate the over-smoothing problem of graph-based models.

\noindent \textbf{Sequential Recommendation.} Initial approaches, such as FPMC \cite{rendle2010factorizing} and GRU4Rec \cite{hidasi2015session}, model sequential dependencies using transition-based models or recurrent neural networks.
More recent methods predominantly employ attention and Transformer architectures \cite{vaswani2017attention}, including SASRec \cite{kang2018self} and subsequent models such as DuoRec \cite{qiu2022contrastive}, BSARec \cite{shin2024attentive}, and HSTU \cite{zhai2024actions}, to capture dependencies among items over longer interaction histories.
LRURec \cite{yue2024linear} explores an efficient alternative to self-attention by employing linear recurrent units to model long-range sequential dependencies.
Our benchmark also includes point-of-interest (POI) recommendation models such as LSTPM \cite{sun2020go} and GeoSAN \cite{lian2020geography}.
These methods incorporate location coordinates and spatio-temporal information into user behavior modeling, allowing them to better capture mobility patterns.

\noindent \textbf{Generative Recommendation.} VQ-Rec~\cite{hou2023learning} and TIGER~\cite{rajput2023recommender} are early approaches in this paradigm, which derive item codes from textual features.
LETTER \cite{wang2024learnable} learns identifiers that jointly preserve semantic similarity, collaborative structure, and code diversity. 
RPG \cite{hou2025generating} generates the components of longer semantic identifiers in parallel while constraining predictions to valid items. 

\section{Example User-Group Labels}
\label{app:data-format}
We show two sample users with accessibility needs from each dataset in Table~\ref{tab:data-example}, with the review evidence behind each label.

\begin{table*}[t]
\caption{Example users with accessibility needs. The evidence span is in bold within a review excerpt.}
\label{tab:data-example}
\centering
\footnotesize
\setlength{\tabcolsep}{3pt}
\begin{adjustbox}{max width=\textwidth}
\begin{tabular}{@{}lllp{8.8cm}@{}}
\toprule
Dataset & \texttt{user\_id} & Evidence type & Review excerpt \\
\midrule
\multirow{2}{*}{TripAdvisor AU} & 3274B2BC2A1AD74E54A087AD2673267F & Own needs & ``\dots{} galleries and craft gift shops. \textbf{My mobility is limited to walking with a walking stick, hotel very accessible.} Bed comfortable, bathroom well appointed, \dots'' \\
 & 2D9088E2BAB866A34C058ECB474301AD & Companion's needs & ``\dots{} visiting friends/family in the area. \textbf{The management kindly put us in a room with a walk in shower to accommodate my mothers mobility issues.} The room itself was clean \dots'' \\
\midrule
\multirow{2}{*}{Yelp PA} & \texttt{DAMFQip68-83jNY-R5\_OwQ} & Own needs & ``\dots{} One other note - \textbf{I am handicapped (low vision/blind) and the place is extremely dark}. \dots'' \\
 & \texttt{9\_zCMeajHhVu68uoJDYDnQ} & Companion's needs & ``\dots{} The food was delicious. \textbf{The only drawback was there was no handicap access which was a problem for my mother in law.} The price was reasonable \dots'' \\
\midrule
\multirow{2}{*}{Yelp FL} & \texttt{14-vf4RzN4vH28hz9wOd\_A} & Own needs & ``\dots{} Please be considerate of \textbf{people like me who have a hearing disability}.'' \\
 & \texttt{NlxVYnzARL0HY34oRK78cQ} & Companion's needs & ``\dots{} coupon was only \$12.50 ea. \textbf{All walkways are paved making it great for my wife who uses a walker.} Lots of shade and places \dots'' \\
\bottomrule
\end{tabular}
\end{adjustbox}
\end{table*}

\section{Further Experiment Details}
\subsection{LLM Screening Prompt}
\label{app:llm-prompt}
Before human annotation, we screen users with an LLM to narrow the annotation pool, and the prompt instructs the model to retain borderline cases rather than risk missing users with accessibility needs (Figure~\ref{fig:llm-prompt}).

\begin{figure}[t]
  \centering
  \fbox{\begin{minipage}{0.96\columnwidth}
    \scriptsize\raggedright
    \textbf{System prompt.} You are a high-recall screener for accessibility-related hotel reviewers. It is far better to include a borderline case (false positive) than to miss a genuine one (false negative).\par
    \textit{Labels.} label=1 if there is any evidence, even weak, indirect, or ambiguous, that the reviewer or their travel companion has accessibility needs, uses assistive devices, or evaluates accessibility features; label=0 if there is clearly no signal at all.\par
    \textit{Signals.} Impairments (e.g., paralysis, amputation, arthritis, MS, blindness, deafness, autism, dementia); assistive devices (e.g., wheelchair, walker, crutches, hearing aid, guide dog, mobility scooter); infrastructure needs (e.g., accessible room, roll-in shower, grab bars, ramp, step-free access); a companion with any of these, or an elderly companion with mobility difficulties; repeated comments on accessibility features across reviews; recent surgery, injury, or chronic pain affecting mobility; indirect hints such as difficulty with stairs or requesting a ground-floor room.\par
    \textit{Decision rule.} When in doubt, include (label=1). A single weak signal in any review is enough. Output only a JSON object \texttt{\{"label": 0 or 1, "reasoning": "brief explanation"\}}.\par\smallskip
    \textbf{User prompt.} \textit{Reviews.} [1] $\langle$review 1$\rangle$ \dots{} [$m$] $\langle$review $m$$\rangle$.
    \textit{Word frequency.} $\langle$term group$\rangle$ mentioned in $k$ of $n$ reviews, \dots{} This pattern may indicate someone who consistently evaluates accessibility features. Check whether these mentions reflect genuine accessibility awareness.
    \textit{Task.} Screen this user. Is there any accessibility signal, even weak or indirect, in any review? Return JSON.
  \end{minipage}}
  \caption{Prompt for LLM screening, condensed for space. The user prompt holds the reviews of one chunk of a user's history, and the word-frequency part is added only when these reviews mention at least three groups of accessibility-related terms.}
  \label{fig:llm-prompt}
\end{figure}

\subsection{Shared Pattern Details}
\label{sec:shared-pattern-examples}

\begin{figure}
    \centering
    \includegraphics[width=0.9\linewidth]{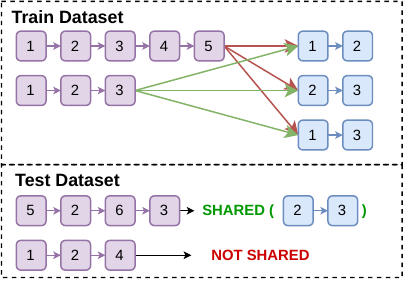}
    \caption{Illustration of shared pattern extraction and test transition classification with a sliding window of size $\alpha=3$. Ordered item pairs appearing in at least two training sequences are identified as shared patterns. A test transition is classified as shared if it matches any extracted pattern.}
    \label{fig:shared-pattern}
\end{figure}

This section formally defines shared patterns and explains how test interactions are classified. Given a training interaction sequence $\mathcal{S}_u = [i_1, i_2, \ldots, i_{n_u}]$ for user $u$, we first extract all ordered pairs $\{ (i_1, i_2), (i_1, i_3), \dots, (i_1, i_{\alpha}), (i_2, i_3), \dots, (i_{n_u-1}, i_{n_u}) \}$, where $\alpha$ is the sliding window size. We then construct the shared pattern set $\mathcal{P}$ by retaining pairs that appear in the training sequences of at least two distinct users.

For each test interaction $i_{n_u+1}$, we construct a set of candidate transitions from the user's recent history:
$$
\mathcal{P}_u = \{(i_j, i_{n_u+1}) \mid \max(1,n_u+2-\alpha) \leq j \leq n_u\}.
$$
A test interaction is classified as \textbf{shared} if at least one candidate transition matches a shared pattern, i.e., $\mathcal{P}_u \cap \mathcal{P} \neq \emptyset$. Otherwise, it is classified as non-shared. Finally, the proportion of shared test interactions in the user group $\mathcal{G}$ is computed as $T_{\mathcal{G}}/|\mathcal{U}_{\mathcal{G}}|$, where $T_{\mathcal{G}}$ is the number of shared test interactions and $|\mathcal{U}_{\mathcal{G}}|$ is the total number of evaluated users, assuming one test interaction per user.

Figure~\ref{fig:shared-pattern} illustrates the shared pattern extraction and classification process with a sliding window of size $\alpha=3$. From the training sequences, we extract ordered item pairs within each window and identify three shared patterns: $(1,2)$, $(2,3)$, and $(1,3)$, each appearing in at least two users' histories. In the test set, the transition $(2,3)$ is classified as shared because it matches an extracted pattern, whereas $(2,4)$ is classified as non-shared as it does not match any shared patterns.

\subsection{Debiasing Method Hyperparameters}
\label{sec:fairness-hyperparam}
For debiasing methods, we tune the hyperparameter of each method on the validation split. We use the following search ranges: IPW $\alpha \in \{0.25, 0.5, 0.75, 1\}$, Reg $\lambda \in \{0.5, 1, 2, 5\}$, S-DRO $\eta \in \{0.001, 0.01, 0.1\}$, In-UCDS $\beta \in \{0.001, 0.01, 0.1, 1\}$, and UFR $\epsilon \in \{0, 0.25, 0.5\}$. We select checkpoints based on validation NDCG@10.

\section{HR@20 and NDCG@20 Results}
\label{app:rq1-k20}
To examine whether the accuracy gap in Section~\ref{sec:rq1} depends on the ranking cutoff, we also evaluate all models with HR@20 and NDCG@20, and users with accessibility needs still fall behind general users for every model and dataset (Table~\ref{tab:rq1-results-k20}).

\begin{table*}[t]
    \centering
     \caption{Mean HR@20 and NDCG@20 (\%) of all users ($\mathcal{U}$), users with accessibility needs ($\mathcal{U}_{\mathrm{a}}$) and general users ($\mathcal{U}_{\mathrm{g}}$). \textmd{RG is the relative gap (Eq.~\ref{eq:rg}). The best and second-best results in each column are highlighted in \textbf{bold} and with \underline{underline}, respectively.}}
    \label{tab:rq1-results-k20}
    \begin{adjustbox}{max width=\textwidth}
    \setlength{\tabcolsep}{1.5pt}
    \renewcommand{\arraystretch}{0.9}
    \begin{tabular}{ll cccccccc cccccccc cccccccc}
    \toprule
          \multirow{3}{*}{Category} & \multirow{3}{*}{Model} & \multicolumn{8}{c}{Yelp PA} & \multicolumn{8}{c}{Yelp FL} & \multicolumn{8}{c}{TripAdvisor AU} \\
         \cmidrule(lr){3-10} \cmidrule(lr){11-18} \cmidrule(lr){19-26}
         & & \multicolumn{4}{c}{HR (\%)} & \multicolumn{4}{c}{NDCG (\%)} & \multicolumn{4}{c}{HR (\%)} & \multicolumn{4}{c}{NDCG (\%)} & \multicolumn{4}{c}{HR (\%)} & \multicolumn{4}{c}{NDCG (\%)} \\
         \cmidrule(lr){3-6} \cmidrule(lr){7-10} \cmidrule(lr){11-14}
         \cmidrule(lr){15-18} \cmidrule(lr){19-22} \cmidrule(lr){23-26}
         & & $\mathcal{U}$ & $\mathcal{U}_{\mathrm{a}}$ & $\mathcal{U}_{\mathrm{g}}$ & RG (\%) & $\mathcal{U}$ & $\mathcal{U}_{\mathrm{a}}$ & $\mathcal{U}_{\mathrm{g}}$ & RG (\%) & $\mathcal{U}$ & $\mathcal{U}_{\mathrm{a}}$ & $\mathcal{U}_{\mathrm{g}}$ & RG (\%) & $\mathcal{U}$ & $\mathcal{U}_{\mathrm{a}}$ & $\mathcal{U}_{\mathrm{g}}$ & RG (\%) & $\mathcal{U}$ & $\mathcal{U}_{\mathrm{a}}$ & $\mathcal{U}_{\mathrm{g}}$ & RG (\%) & $\mathcal{U}$ & $\mathcal{U}_{\mathrm{a}}$ & $\mathcal{U}_{\mathrm{g}}$ & RG (\%) \\
         \midrule
         \multirow{4}{*}{General}
         & MF-BPR & 4.77 & 2.82 & 4.84 & -41.7 & 1.75 & 1.09 & 1.77 & -38.7
         & 5.44 & 3.05 & 5.52 & -44.9 & 2.01 & 1.04 & 2.04 & -49.0
         & 5.60 & 5.31 & 5.63 & -5.6 & 1.71 & 1.65 & 1.72 & -3.8 \\
         & LightGCN & 5.56 & 3.67 & 5.63 & -34.7 & 2.14 & 1.53 & 2.16 & -29.6
         & 6.32 & 3.80 & 6.41 & -40.7 & 2.44 & 1.48 & 2.48 & -40.4
         & 7.88 & 7.43 & 7.92 & -6.2 & 2.60 & 2.40 & 2.62 & -8.4 \\
         & SGL & 5.68 & 4.12 & 5.73 & -28.1 & 2.13 & 1.62 & 2.15 & -24.6
         & 6.29 & 3.56 & 6.38 & -44.1 & 2.34 & 1.39 & 2.38 & -41.7
         & 7.94 & 7.59 & 7.96 & -4.8 & 2.59 & 2.47 & 2.60 & -5.2 \\
         & SimGCL & 5.99 & 3.89 & 6.06 & -35.9 & 2.21 & 1.55 & 2.24 & -30.5
         & 6.14 & 3.78 & 6.22 & -39.3 & 2.24 & 1.32 & 2.27 & -42.0
         & 5.02 & 4.61 & 5.05 & -8.9 & 1.60 & 1.49 & 1.61 & -7.4 \\
         \midrule
         \multirow{9}{*}{Sequential}
         & FPMC & 4.36 & 2.87 & 4.41 & -34.8 & 1.68 & 1.16 & 1.70 & -31.9
         & 5.00 & 3.26 & 5.07 & -35.7 & 1.89 & 1.14 & 1.91 & -40.5
         & 7.52 & 6.81 & 7.57 & -10.0 & 2.48 & 2.21 & 2.50 & -11.5 \\
         & SASRec & 4.79 & 3.51 & 4.84 & -27.5 & 1.67 & 1.18 & 1.69 & -29.8
         & 5.17 & 3.68 & 5.23 & -29.6 & 1.76 & 1.19 & 1.78 & -33.2
         & 9.90 & 9.55 & 9.93 & -3.8 & 3.39 & 3.17 & 3.41 & -7.3 \\
         & LSTPM & 4.58 & 3.39 & 4.62 & -26.6 & 1.87 & 1.31 & 1.89 & -30.6
         & 5.13 & 3.35 & 5.19 & -35.4 & 2.02 & 1.36 & 2.04 & -33.4
         & 9.63 & 9.25 & 9.66 & -4.1 & 3.82 & 3.55 & 3.84 & -7.5 \\
         & GRU4Rec & 7.44 & 5.32 & 7.51 & -29.3 & 2.94 & \underline{2.15} & 2.96 & -27.8
         & 8.04 & \underline{6.26} & 8.10 & -22.7 & 3.15 & \textbf{2.44} & 3.17 & -22.9
         & 11.17 & 10.33 & 11.24 & -8.1 & 4.30 & 3.84 & 4.33 & -11.4 \\
         & HSTU & 7.52 & 5.83 & 7.58 & -23.1 & 2.81 & \textbf{2.24} & 2.83 & -21.0
         & 8.05 & 5.83 & 8.13 & -28.2 & 2.92 & 2.06 & 2.95 & -30.5
         & \underline{12.84} & \underline{11.90} & \underline{12.92} & -7.9 & \underline{4.73} & \underline{4.35} & \underline{4.76} & -8.6 \\
         & GeoSAN & 7.66 & 5.08 & 7.75 & -34.4 & \underline{3.02} & 2.02 & \underline{3.06} & -34.1
         & 8.45 & 5.99 & 8.53 & -29.7 & \textbf{3.34} & \underline{2.34} & \textbf{3.37} & -30.6
         & 12.35 & 11.17 & 12.45 & -10.3 & 4.71 & 4.31 & 4.74 & -9.3 \\
         & BSARec & 7.98 & 5.55 & 8.07 & -31.2 & 2.99 & 2.05 & 3.02 & -32.3
         & 8.60 & 5.74 & 8.70 & -34.0 & 3.13 & 2.11 & 3.16 & -33.4
         & 12.65 & 11.69 & 12.73 & -8.1 & 4.57 & 4.16 & 4.60 & -9.6 \\
         & LRURec & \underline{8.00} & 5.60 & \underline{8.08} & -30.7 & 2.93 & 2.08 & 2.97 & -29.9
         & 8.68 & 5.64 & 8.78 & -35.8 & 3.12 & 2.03 & 3.16 & -35.8
         & 12.71 & 11.59 & 12.80 & -9.4 & 4.67 & 4.14 & 4.71 & -12.1 \\
         & DuoRec & \textbf{8.11} & \textbf{5.91} & \textbf{8.18} & -27.7 & \textbf{3.04} & 2.12 & \textbf{3.07} & -31.0
         & \textbf{8.88} & 6.09 & \textbf{8.97} & -32.1 & \underline{3.25} & 2.24 & \underline{3.29} & -31.7
         & \textbf{12.97} & \textbf{12.42} & \textbf{13.01} & -4.5 & \textbf{4.75} & \textbf{4.41} & \textbf{4.78} & -7.7 \\
         \midrule
         \multirow{4}{*}{Generative}
         & TIGER & 5.56 & 4.24 & 5.61 & -24.4 & 2.25 & 1.78 & 2.27 & -21.8
         & 5.94 & 4.16 & 6.01 & -30.9 & 2.37 & 1.62 & 2.40 & -32.5
         & 8.28 & 7.02 & 8.39 & -16.3 & 3.16 & 2.59 & 3.20 & -19.2 \\
         & LETTER & 6.47 & 4.49 & 6.54 & -31.4 & 2.61 & 1.86 & 2.64 & -29.4
         & 6.05 & 4.37 & 6.11 & -28.6 & 2.38 & 1.64 & 2.40 & -31.5
         & 7.22 & 6.68 & 7.26 & -7.9 & 2.68 & 2.40 & 2.71 & -11.2 \\
         & RPG & 6.86 & 5.05 & 6.93 & -27.1 & 2.88 & 2.00 & 2.91 & -31.3
         & 7.69 & 5.62 & 7.76 & -27.6 & 3.14 & \underline{2.34} & 3.16 & -26.0
         & 11.68 & 10.39 & 11.78 & -11.7 & 4.67 & 3.89 & 4.73 & -17.7 \\
         & VQ-Rec & 7.69 & \underline{5.90} & 7.76 & -24.0 & 2.79 & 2.08 & 2.82 & -26.3
         & \underline{8.74} & \textbf{6.40} & \underline{8.83} & -27.5 & 3.09 & 2.30 & 3.11 & -26.2
         & 12.79 & 11.61 & 12.88 & -9.9 & 4.54 & 4.03 & 4.57 & -11.9 \\
         \bottomrule
    \end{tabular}
    \end{adjustbox}
\end{table*}

\section{Debiasing Methods on Other Backbones}
\label{app:rq3-backbones}
\begin{figure*}[t]
\centering
\includegraphics[width=\textwidth]{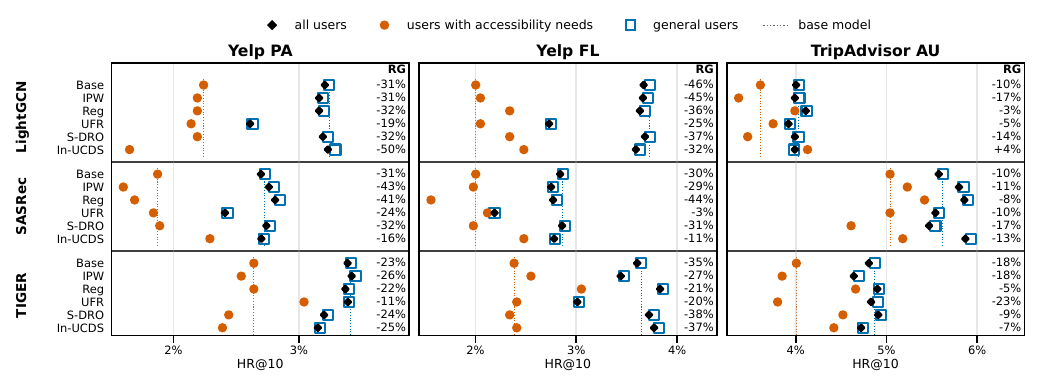}
\vspace{-0.8cm}
\caption{Debiasing methods on LightGCN, SASRec, and TIGER across the three datasets. The dotted lines mark the base model's performance on $\mathcal{U}_{\mathrm{a}}$ and $\mathcal{U}_{\mathrm{g}}$. RG is the relative gap (Eq.~\ref{eq:rg}).}
\label{app:fig:rq3-backbones}
\end{figure*}

Figure~\ref{app:fig:rq3-backbones} extends Section~\ref{sec:rq3} to LightGCN, SASRec, and TIGER, and, as with SGL, LRURec, and RPG, users with accessibility needs still receive worse recommendations than general users for almost every backbone and method.

\end{document}